\documentclass[11pt]{article}
\usepackage[a4paper,margin=2.5cm]{geometry}
\usepackage{amsmath}
\usepackage{amssymb}
\usepackage{amsthm}
\IfFileExists{newtxtext.sty}{\usepackage{newtxtext}
  \usepackage[subscriptcorrection]{newtxmath}}{\usepackage{mathptmx}}
\usepackage[round,authoryear]{natbib}
\usepackage{graphicx}
\usepackage{url}
\usepackage[hidelinks,hypertexnames=false]{hyperref}
\def\T{{ \mathrm{\scriptscriptstyle T} }}
\newcommand{\E}{E}
\newcommand{\pr}{\mathrm{pr}}
\newcommand{\cI}{\mathcal{I}}

\theoremstyle{plain}
\newtheorem{theorem}{Theorem}
\newtheorem{corollary}{Corollary}
\newtheorem{proposition}{Proposition}

\theoremstyle{definition}
\newtheorem{remark}{Remark}
\newtheorem{algo}{Algorithm}

\newcommand{\tbl}[2]{\caption{#1}#2}
\newenvironment{tabnote}{\par\smallskip\footnotesize\leftskip=2em\rightskip=2em\parfillskip=0pt plus 1fil\noindent}{\par}
\newenvironment{keywords}{\par\medskip\noindent\textit{Keywords:}\ }{\par}

\title{The size of permutation-calibrated specification tests under
heteroscedasticity, and a sign-flip remedy}
\author{Marcell Moln\'ar and Zolt\'an Madari\\[6pt]
\normalsize Corvinus University of Budapest, F\H{o}v\'am t\'er 8, 1093 Budapest, Hungary\\
\normalsize \texttt{marcell.molnar2@stud.uni-corvinus.hu}, \texttt{zoltan.madari@uni-corvinus.hu}}
\date{}

\begin{document}
\maketitle

\begin{abstract}
Residual-based specification tests are often calibrated by permuting
residuals, which is exact when the residuals are exchangeable. For tests that
project held-out residuals onto a direction learned from the other half of
the sample, and for fixed-dimensional quadratic statistics such as spline
sieves, we give the limiting size of this calibration under
heteroscedasticity in closed form. The size exceeds the nominal level by an
amount determined by how the test direction, or the test features, covary
with the conditional variance. The amount can be estimated, with a standard
error, from the data at hand, and a local-power expansion shows that the
same factor distorts the power of the permutation test. Calibration by
random sign flips removes the problem: it needs no variance model and is
asymptotically valid under the heteroscedastic conditional-mean null,
provided no single held-out observation dominates the direction, a condition
that can be checked. In simulations both the theory and its plug-in
estimate match the observed sizes, and diabetes progression data illustrate
the diagnostic.
\end{abstract}


\section{Introduction}\label{sec:intro}

Let $(X_i,Y_i)$ $(i=1,\dots,n)$ be independent copies of $(X,Y)$, with
$X\in[0,1]^d$, and let $w(x)\in\mathbb{R}^q$ contain the working-model
features, including a constant, $w(x)=(1,x\T)\T$ for a linear model. We test
\[
H_0:\ \E(Y\mid X)=w(X)\T\beta\quad\text{for some }\beta\in\mathbb{R}^q,
\]
allowing the conditional variance $\sigma^2(x)=\mathrm{var}(Y\mid X=x)$ to
vary.

Kernel and series tests \citep{HongWhite1995,Zheng1996,FanHuang2001} are
consistent, and integrated conditional moment tests
\citep{Bierens1990,Stute1997} detect every $n^{-1/2}$ local alternative in
fixed $d$, but their power against a fixed deviation can fall quickly as $d$
grows. Fixed-sieve tests project
residuals onto a basis chosen in advance and have no power against
alternatives orthogonal to it: an additive spline sieve with pairwise
products is blind to $(x_1-1/2)(x_2-1/2)(x_3-1/2)$ under a uniform design.
Learning the direction avoids such blind regions. Residual-prediction tests
\citep{ShahBuhlmann2018} use a parametric bootstrap, while the generalized
residual-prediction test \citep{Jankova2020}, the generalized and the
projected covariance measures \citep{ShahPeters2020,Lundborg2024} learn a
direction on part of the sample and use a normal approximation on the rest.

Permuting the held-out residuals is the natural finite-sample calibration of
such tests, and of fixed sieves, because it is exact under exchangeability
and needs no error model \citep{FreedmanLane1983,Winkler2014}. Given the
direction, its failure under heteroscedasticity is the mechanism identified
by \citet{Romano1990} and repaired by studentization
\citep{Janssen1997,ChungRomano2013,DiCiccio2017}; sign-change tests
\citep{Canay2017,Hemerik2020} and the Rademacher wild bootstrap
\citep{Mammen1993,DavidsonFlachaire2008,HardleMammen1993,Stute1998} are the
other repair. Our contribution is to make the failure quantitative for
learned directions and sieves. Theorem~\ref{thm:het} gives the limiting size
of the permutation calibration through one inflation factor $\kappa$, under
an observable negligibility condition on the direction; Theorem~\ref{thm:quad} does the same for
fixed-dimensional quadratic statistics through two eigenvalue spectra, with a
feasible plug-in; Corollary~\ref{cor:diag} estimates the size a reported
permutation p-value actually had; and Proposition~\ref{prop:power} shows that
$\kappa$ also distorts power. Sign flips remove the distortion for both kinds
of statistic.

\section{The test}\label{sec:test}

\begin{algo}\label{alg:split}
Split $\{1,\dots,n\}$ into $\cI_1$ of size $m$ and $\cI_2$ of size $k=n-m$,
independently of the data \citep{Cox1975}. Write $W_2$ for the $k\times q$
matrix with rows $w(X_i)\T$ $(i\in\cI_2)$ and $P_2$ for the projection onto
its column span.

\textit{Step 1.} Fit $\hat\beta$ by least squares on $\cI_1$ and set
$e_i=Y_i-w(X_i)\T\hat\beta$ for all $i$.

\textit{Step 2.} Apply a learner to $\{(X_i,e_i):i\in\cI_1\}$ to obtain
$\hat g$, and set $u=(I-P_2)\hat g_2/\|(I-P_2)\hat g_2\|$, where
$\hat g_2=\{\hat g(X_i)\}_{i\in\cI_2}$.

\textit{Step 3.} With $e_2=(e_i)_{i\in\cI_2}$, compute $T=(u\T e_2)^2$
and $T_b=\{u\T(\xi_b\circ e_2)\}^2$ $(b=1,\dots,B)$, where the $\xi_b$ are
independent vectors of independent Rademacher signs and $\circ$ is the
entrywise product. Report $p_{\mathrm F}=\{1+\#(b:T_b\ge T)\}/(B+1)$.
\end{algo}

The permutation p-value $p_{\mathrm P}$ replaces $\xi_b\circ e_2$ by a random
permutation of $e_2$. The studentized p-value is
$p_{\mathrm S}=\pr\{\chi^2_1\ge T/\hat v\}$ with
$\hat v=\sum_{i\in\cI_2}u_i^2e_i^2$, a heteroscedasticity-consistent
variance \citep{White1980}; as $\hat v$ is invariant under sign flips,
$p_{\mathrm F}$ is automatically studentized. The learner may use
randomness, such as initializations, provided it is independent of the
held-out outcomes; the validity results use nothing else. For instance
$\hat g(x)=\{w(x)\T\hat\beta\}^2$ gives a split-sample version of Ramsey's
\citeyearpar{Ramsey1969} RESET. The simulations use an ensemble of eight
two-layer Kolmogorov--Arnold networks \citep{Liu2024},
$\hat g(x)=\sum_{r=1}^{Q}\Phi_r\{\sum_{j=1}^d\phi_{rj}(x_j)\}$ with
$Q=d+1$ and cubic B-spline activations on two grid intervals, trained from
fixed initializations by 800 Adam steps.

Write $\varepsilon_i=Y_i-w(X_i)\T\beta$ and $\delta=\beta-\hat\beta$. Under
$H_0$, $e_2=\varepsilon_2+W_2\delta$ and $u\T W_2=0$, so
\begin{equation}\label{eq:inv}
u\T e_2=u\T\varepsilon_2 .
\end{equation}
Let $\mathcal G$ be generated by the training half and by $X_i$
$(i\in\cI_2)$, so that $u$ is fixed given $\mathcal G$; fitting the working
model on $\cI_1$ only keeps $u$ independent of $\varepsilon_2$. If $\beta$
were known, $p_{\mathrm F}$ would be exact for independent errors symmetric
about zero and $p_{\mathrm P}$ for exchangeable ones
\citep[Ch.~15]{LehmannRomano2005}. With $\hat\beta$, the observed statistic
is still $u\T\varepsilon_2$, but the sign-flip reference has conditional
variance $\E(\hat v\mid\mathcal G)=v+\sum_iu_i^2(w_i\T\delta)^2$, where
$v=\sum_iu_i^2\sigma^2(X_i)$. The excess is nonnegative and at most
$\max_iu_i^2\,\|W_2\delta\|^2=O_p(\max_iu_i^2)$, so sign flips are
conservative to first order in small samples (Table~S2), and the size
results below are asymptotic.

\section{Theory}\label{sec:theory}

Let $\sigma_i^2=\sigma^2(X_i)$, $\bar\sigma^2=\E\{\sigma^2(X)\}$,
$\bar\sigma_2^2=k^{-1}\sum_{i\in\cI_2}\sigma_i^2$ and
\[
\kappa=\frac{v}{\bar\sigma^2}
=\frac{\bar\sigma_2^2}{\bar\sigma^2}+\frac{1}{\bar\sigma^2}
\sum_{i\in\cI_2}\Bigl(u_i^2-\frac1k\Bigr)\bigl(\sigma_i^2-\bar\sigma_2^2\bigr).
\]
The first term is $1+O_p(k^{-1/2})$; the second is $k$ times the empirical
covariance of $u_i^2$ and $\sigma_i^2$ over $\cI_2$, so $\kappa$ exceeds one
by a non-vanishing amount when that covariance stays positive.

\begin{theorem}\label{thm:het}
Suppose $H_0$ holds, $m/n\to\gamma\in(0,1)$, $\E(\varepsilon^4\mid X)\le C$
and $\sigma^2(X)\ge c>0$ almost surely, $\E\|w(X)\|^4<\infty$,
$\E\{w(X)w(X)\T\}$ is nonsingular, and
$\max_{i\in\cI_2}u_i^2\to0$ in probability. Then

(i) for fixed $B$, $\pr(p_{\mathrm F}\le\alpha)\to\lfloor\alpha(B+1)\rfloor/(B+1)$
and $\pr(p_{\mathrm S}\le\alpha)\to\alpha$;

(ii) if $B\to\infty$, then
$\pr(p_{\mathrm P}\le\alpha\mid\mathcal G)-2\bar\Phi(z_{1-\alpha/2}\kappa^{-1/2})\to0$
in probability, where $\bar\Phi=1-\Phi$, and hence
$\pr(p_{\mathrm P}\le\alpha)-\E\{2\bar\Phi(z_{1-\alpha/2}\kappa^{-1/2})\}\to0$;
if $\kappa\to\kappa_0$ in probability, the limit is
$2\bar\Phi(z_{1-\alpha/2}\kappa_0^{-1/2})$.
\end{theorem}

Given $\mathcal G$, $u\T e_2/v^{1/2}$ is asymptotically standard normal, and
so is the sign-flip law after scaling by $\hat v^{1/2}$. The permutation law
is asymptotically normal with variance equal to the average squared
residual, by the Lindeberg-type combinatorial central limit theorem of
\citet{Hajek1961}, so the observed statistic is over-dispersed by $\kappa$;
the proof is in the Supplementary Material. The negligibility condition
$\max_iu_i^2\to0$ is the Lindeberg condition for $u\T\varepsilon_2$ and
cannot be dropped for non-normal errors. For bounded $w$ it holds when the
held-out peak-to-average ratio
$\max_i\hat g(X_i)^2/\{k^{-1}\|(I-P_2)\hat g_2\|^2\}$ is $o_p(k)$, for
instance when $\hat g$ is bounded and its projected held-out variance
$k^{-1}\|(I-P_2)\hat g_2\|^2$ stays bounded away from zero. Bounding $\hat g$
is easy, but a learner fitted to noise under $H_0$ need not keep the projected
variance away from zero, so the condition is an assumption on the learner;
$\max_iu_i^2$ is observed with the data, and the Berry--Esseen bound on the
error of the normal approximation is of order $\max_i|u_i|$, which is
informative only when $\max_iu_i^2$ is small.

\begin{corollary}\label{cor:diag}
Under the conditions of Theorem~\ref{thm:het}, let
$\hat s^2=k^{-1}\sum_{i\in\cI_2}(e_i-\bar e_2)^2$ and $\hat\kappa=\hat
v/\hat s^2$. Then $\hat\kappa-\kappa\to0$ in probability, and
$\pr(p_{\mathrm P}\le\alpha)-\E\{2\bar\Phi(z_{1-\alpha/2}\hat\kappa^{-1/2})\}\to0$
as $B\to\infty$.
\end{corollary}

The error $\hat\kappa-\kappa$ is dominated by
$\sum_iu_i^2(\varepsilon_i^2-\sigma_i^2)/\bar\sigma^2$, whose conditional
variance is at most $\sum_iu_i^4\E(\varepsilon_i^4\mid X_i)/\bar\sigma^4$; we
report its plug-in $s_\kappa=(\sum_iu_i^4e_i^4)^{1/2}/\hat s^2$ as an
approximate standard error. As $t\mapsto2\bar\Phi(z_{1-\alpha/2}t^{-1/2})$ is
increasing, the interval $\hat\kappa\pm2s_\kappa$ maps to an approximate
interval for the size a permutation p-value had, which can be reported with
it, together with $\max_iu_i^2$.

The same mechanism affects quadratic statistics. Let $\Phi$ be an $n\times
M$ matrix with rows $\phi_i=\phi(X_i)$ that depend on the covariates only
and satisfy $\Phi\T W=0$, where $W$ has rows $w(X_i)\T$; as $w$ contains a
constant, $\sum_i\phi_i=0$, which centres the permutation law. Let
$Q(v)=n^{-1}v\T\Phi\Lambda_n\Phi\T v$ for a positive semidefinite
$\Lambda_n$ that depends on the covariates only, and calibrate $Q(e)$, with
$e$ the full-sample least-squares residuals, by permuting $e$ or by flipping
its signs.

\begin{theorem}\label{thm:quad}
Suppose $H_0$ and the moment conditions of Theorem~\ref{thm:het} hold, $M$
is fixed, $\Lambda_n\to\Lambda$, $n^{-1}\Phi\T\Phi\to\Sigma_\phi$ and
$n^{-1}\sum_i\sigma_i^2\phi_i\phi_i\T\to\Sigma_\sigma$ in probability,
with $\Sigma_\phi$ positive definite, and
$n^{-1}\max_i\|\phi_i\|^2\to0$ in probability. Then

(i) $\pr(p_{\mathrm F}\le\alpha)\to\lfloor\alpha(B+1)\rfloor/(B+1)$ for fixed $B$;

(ii) if $B\to\infty$, then
$\pr(p_{\mathrm P}\le\alpha)\to\pi_\alpha(\mu,\nu)=\pr(\sum_j\mu_jZ_j^2\ge c_\alpha)$,
where $\mu_1,\dots,\mu_M$ are the eigenvalues of
$\Lambda^{1/2}\Sigma_\sigma\Lambda^{1/2}$, $c_\alpha$ is the $1-\alpha$
quantile of $\sum_j\nu_jZ_j^2$ with $\nu_j$ the eigenvalues of
$\bar\sigma^2\Lambda^{1/2}\Sigma_\phi\Lambda^{1/2}$, and the $Z_j$ are
independent standard normal variables;

(iii) $\pi_\alpha(\hat\mu,\hat\nu)\to\pi_\alpha(\mu,\nu)$ in probability,
where $\hat\mu$ and $\hat\nu$ are the eigenvalues of
$\Lambda_n^{1/2}\hat\Sigma\Lambda_n^{1/2}$ and $\hat
s^2\Lambda_n^{1/2}(n^{-1}\Phi\T\Phi)\Lambda_n^{1/2}$, with
$\hat\Sigma=n^{-1}\sum_ie_i^2\phi_i\phi_i\T$ and $\hat s^2$ the mean squared
residual.
\end{theorem}

With $M=1$ and $\Lambda=1$, part (ii) is Theorem~\ref{thm:het}(ii) with
$\kappa=\mu_1/\nu_1$, and the two spectra coincide when
$\E[\{\sigma^2(X)-\bar\sigma^2\}\phi(X)\phi(X)\T]=0$. All three calibrations
are invariant to rescaling $\Lambda_n$; the ridge statistic of
\S~\ref{sec:sims} has $n\Lambda_n=n(\Phi\T\Phi+\lambda
I)^{-1}\Phi\T\Phi(\Phi\T\Phi+\lambda I)^{-1}\to\Sigma_\phi^{-1}$, so its
fixed penalty only improves conditioning. The results are for fixed $M$; we
make no claim when $M$ grows with $n$.

Local power shows that $\kappa$ matters beyond size. Let
$\E(Y\mid X)=w(X)\T\beta+h_ng(X)$ with $g$ bounded, $\E\{w(X)g(X)\}=0$ and
$h_n\to0$, write $g_2=\{g(X_i)\}_{i\in\cI_2}$ and
$\Psi(\lambda,c)=\pr\{\chi^2_1(\lambda)\ge c\}$ for a noncentral
$\chi^2_1$ variable, and let $\mu_n=h_nu\T g_2/v^{1/2}$, which is
$\mathcal G$-measurable.

\begin{proposition}\label{prop:power}
Under the conditions of Theorem~\ref{thm:het} with $\varepsilon=Y-\E(Y\mid
X)$, as $B\to\infty$,
$\pr(p_{\mathrm F}\le\alpha)-\E\{\Psi(\mu_n^2,\chi^2_{1,1-\alpha})\}\to0$, the
same holds for $p_{\mathrm S}$, and
$\pr(p_{\mathrm P}\le\alpha)-\E\{\Psi(\mu_n^2,\chi^2_{1,1-\alpha}/\kappa)\}\to0$.
\end{proposition}

Under local alternatives the power of all three tests tends to one if
and only if $\mu_n^2\to\infty$ in probability; consistency against fixed
alternatives is shown in the Supplementary Material. With
$\rho_n=|u\T g_2|/\|g_2\|$, the held-out correlation between direction and
deviation, $\mu_n^2\approx kh_n^2\rho_n^2\E(g^2)/v$, so the learner enters
only through $\rho_n$. A fixed sieve keeps $\rho_n$ bounded away from zero for $g$ in its span and
has $\rho_n\to0$ for $g$ orthogonal to it; a learner adapts to $g$ only when
the training signal is detectable. We therefore do not
expect the split test to attain, uniformly over a nonparametric class, the
$n^{-1/2}$ rate of integrated conditional moment tests, but we do not prove
a minimax statement. Under heteroscedasticity the permutation test gains
apparent power through $\kappa>1$, the same distortion as under $H_0$.

Two further p-values are valid whenever their inputs are. If
$p_{\mathrm{sp}}$ is a fixed-sieve p-value,
$p_{\mathrm C}=\min\{1,2\min(p_{\mathrm{sp}},p_{\mathrm F})\}$ is valid under
any dependence between the two. If $p^{(1)},\dots,p^{(S)}$ come from $S$
independent random splits, they are exchangeable, and
$p_{\mathrm X}=\min\{1,2\min_{s\le S}s^{-1}\sum_{t\le s}p^{(t)}\}$ is valid
\citep{Gasparin2025}; with asymptotically valid inputs it is asymptotically
valid for fixed $S$. It never exceeds twice the overall mean, which is valid
under arbitrary dependence \citep{VovkWang2020}.

\textit{Multifidelity working models.} In multifidelity regression a cheap
model $f_L$ is corrected with scarce high-fidelity data
\citep{KennedyOHagan2000,Peherstorfer2018}, for instance linearly and
nonlinearly in $\{x,f_L(x)\}$ by Kolmogorov--Arnold networks
\citep{Howard2024}. Taking $w(x)=\{1,x\T,f_L(x)\}\T$ tests whether the
linear correction suffices. If $f_L$ is a simulator, or is fitted on data
independent of the whole high-fidelity sample, $w$ is a fixed feature map and
the results apply when $\E\{f_L(X)^4\}<\infty$ and $\E\{w(X)w(X)\T\}$ is
nonsingular.

\section{Simulations}\label{sec:sims}

\subsection{Designs and methods}

The data have $d=5$, independent uniform covariates,
$\beta=(1,0.875,0.75,0.625,0.5)\T$ and standard normal noise $\eta$. Under D1, $Y=X\T\beta+\eta$; under HET the noise is $\exp\{2(X_1-1/2)\}\eta$,
and under HET2 it is $\exp\{\sin(2\pi X_1)+X_2-1/2\}\eta$, non-monotone and
depending on two coordinates;
under D7, $Y=X\T\beta+a(X_1-1/2)(X_2-1/2)(X_3-1/2)+\eta$, a pure three-way
interaction, and D7H adds the noise of HET; under D3,
$Y=\tanh(\sum_{j\le4}b_jX_j)\{1+\cos(\pi X_5)\}+\eta$ with
$b=(1,0.83,0.67,0.5)$; under MF, $f_L(x)=\sin(2\pi x_1)+x_2x_3$ and
$Y=0.5+1.2f_L(X)+af_L(X)^2+\eta$, with working features $\{1,X\T,f_L(X)\}\T$.
The fixed sieve has, for each coordinate, a cubic truncated-power basis with
$K$ interior knots at empirical quantiles, and the centred products
$(x_j-1/2)(x_l-1/2)$ $(j<l)$, residualized against the working features
($M=20$ for $K=0$, $M=45$ for $K=5$); its statistic is
$n^{-1}\|\Phi(\Phi\T\Phi+0.5I)^{-1}\Phi\T e\|^2$ at full-sample
least-squares residuals, as Theorem~\ref{thm:quad} requires, and its signs
are flipped on $e_i(1-h_{ii})^{-1/2}$, with $h_{ii}$ the leverages of the
working model, which leaves Theorem~\ref{thm:quad}(i) unchanged and removes a
finite-sample excess for $M=45$ (Table~S1). As a
competitor we use the Cram\'er--von Mises test of \citet{Stute1998} with the
Rademacher wild bootstrap. We use $m=\lfloor n/2\rfloor$, $B=199$ and
$\alpha=0.05$; seeds are fixed and the code reproduces every number.

\subsection{Null rejection rates}

\begin{table}
\centering
\tbl{Null rejection rates at $\alpha=0.05$: observed permutation size, its prediction by Theorems~1 and~2 at the true $\sigma^2$ and by the plug-in estimates, and the sign-flip remedy}{
\begin{tabular}{lcccccccc}
 & & & \multicolumn{4}{c}{Permutation} & & \\
Design & $n$ & $R$ & Observed & Predicted & Plug-in & $z$ & Sign flip & Stud perm \\[2pt]
\multicolumn{9}{l}{\textit{Split test, Theorem~1 and Corollary~1}} \\
D1 & 300 & 400 & 0.037 & 0.050 & 0.053 & -1.3 & 0.025 & 0.035 \\
D1 & 1000 & 200 & 0.060 & 0.050 & 0.051 & 0.6 & 0.070 & 0.060 \\
HET & 300 & 600 & 0.142 & 0.158 & 0.151 & -1.2 & 0.050 & 0.043 \\
HET & 1000 & 200 & 0.170 & 0.191 & 0.189 & -0.8 & 0.055 & 0.045 \\
HET2 & 300 & 400 & 0.168 & 0.160 & 0.159 & 0.4 & 0.048 & 0.050 \\
MF, $a=0$ & 500 & 400 & 0.043 & 0.050 & 0.052 & -0.7 & 0.045 & -- \\
\multicolumn{9}{l}{\textit{Fixed sieve under HET, full-sample residuals, Theorem~2}} \\
$M=20$ & 300 & 2000 & 0.107 & 0.114 & 0.130 & -0.9 & 0.054 & -- \\
$M=45$ & 300 & 2000 & 0.193 & 0.177 & 0.191 & 1.7 & 0.054 & -- \\
$M=20$ & 1000 & 1000 & 0.111 & 0.112 & 0.116 & -0.1 & 0.055 & -- \\
$M=45$ & 1000 & 1000 & 0.161 & 0.177 & 0.184 & -1.3 & 0.046 & -- \\
\end{tabular}}
\label{tab:null}
\begin{tabnote}
Predicted, Theorem~1(ii) with the true $\kappa$ or Theorem~2(ii) with the true spectra; Plug-in, Corollary~1 or Theorem~2(iii); $z$, (observed$-$predicted)/standard error; Sign flip, for the sieve with leverage-adjusted residuals; Stud perm, studentized permutation; $M$, number of sieve features; $R$, replicates. D1 and MF have $\kappa=1$, so their rows do not test the size formula.
\end{tabnote}
\end{table}

Table~\ref{tab:null} compares observed permutation sizes with
Theorems~\ref{thm:het} and~\ref{thm:quad} evaluated at the true $\sigma^2$,
and with their plug-in estimates. Under HET the permutation split test
rejects at 0.142, against 0.158 from the true $\kappa$ and
0.151 from $\hat\kappa$, while sign flips, the studentized
$\chi^2_1$ p-value and studentized permutation reject at 0.050,
0.043 and 0.043. Over the fixed-sieve settings the standardized
differences between observed and predicted sizes are at most 1.7
in absolute value, and the feasible spectra of Theorem~\ref{thm:quad}(iii)
are within 0.017 of the true ones. The size formula also holds for HET with $k=500$, where permutation
rejects at 0.170 against a predicted 0.191, and for HET2, at
0.168 against 0.160; over the heteroscedastic split-test rows
$|z|\le1.2$.

Under D1 the theory predicts exactly $0.05$, since $\kappa=1$, and the
observed rates fall below it. The oracle columns of Table~S3 locate the
cause. Every calibration uses the same observed statistic $T=z^2v$, where
$z=u\T\varepsilon_2/v^{1/2}$ is exactly standard normal given $\mathcal G$
under D1, so the test $z^2\ge\chi^2_{1,0.95}$ is exact by construction. Over
the same replicates it rejects at 0.035, so most of the deficit is
shared sampling variation of $T$, with sd$(z)=0.96$, and not a property
of any calibration; the oracle sign flips reject at 0.035 and the
residual-based ones at 0.025, the small remaining gap being the
first-order conservativeness of \S~\ref{sec:test}. At $n=1000$ the exact test and sign flips reject at
0.065 and 0.070 over 200 replicates. Rows with
$\kappa=1$ do not test the size formula.

For the sieve, plain sign flips exceed the level for $M=45$ at $n=300$
(Table~S1). Leverage-adjusted flips reduce but do not remove the excess under HET:
pooled over 3000 replicates at $n=300$ they reject at
0.056 ($M=20$) and 0.058 ($M=45$), and at most
0.055 at $n=1000$; the Cram\'er--von Mises test rejects at 0.067.

Under HET, $\hat\kappa$ had median relative standard error 0.350;
$\hat\kappa\pm2s_\kappa$ covered $\kappa$ in 0.935 of replicates and the
Chebyshev interval $\hat\kappa\pm0.05^{-1/2}s_\kappa$ in 0.985, and the
$2s_\kappa$ interval mapped to the size scale had median width
0.253. The rule ``plug-in size $>1.5\alpha$'' flagged
0.137 of D1 replicates (Table~S3), so for one data set the
diagnostic should be reported as an interval.

\subsection{Power}

\begin{table}
\centering
\tbl{Rejection rates at $\alpha=0.05$; $n=500$ unless stated}{
\begin{tabular}{lccccccc}
 & & \multicolumn{2}{c}{Split test} & \multicolumn{2}{c}{Fixed sieve} & & \\
Design & $R$ & Perm & Flip & Perm & Flip & Combined & CvM \\[2pt]
\multicolumn{8}{l}{\textit{Outside the sieve span}} \\
D7, $a=12$ & 200 & 0.355 & 0.340 & 0.105 & 0.070 & 0.240 & 0.140 \\
D7, $a=16$ & 200 & 0.670 & 0.665 & 0.065 & 0.040 & 0.555 & 0.290 \\
D7, $a=24$ & 200 & 0.980 & 0.975 & 0.180 & 0.055 & 0.965 & 0.420 \\
D7H, $a=16$ & 200 & 0.355 & 0.180 & 0.225 & 0.050 & 0.155 & 0.205 \\
\multicolumn{8}{l}{\textit{Inside the sieve span}} \\
D3 & 200 & 0.080 & 0.070 & 0.255 & 0.240 & 0.165 & 0.275 \\
MF, $a=0.5$ & 200 & 0.155 & 0.155 & 0.690 & 0.650 & 0.510 & 0.200 \\
MF, $a=0.75$ & 200 & 0.565 & 0.545 & 0.970 & 0.960 & 0.950 & 0.340 \\
\end{tabular}}
\label{tab:power}
\begin{tabnote}
Sieve with $M=45$; Flip for the sieve uses leverage-adjusted residuals; Combined, Bonferroni combination of the two sign-flip p-values; CvM, Cram\'er--von Mises test with Rademacher wild bootstrap \citep{Stute1998}. Monte Carlo standard errors are at most 0.035.
\end{tabnote}
\end{table}

\begin{figure}
\centering
\includegraphics[width=.86\linewidth]{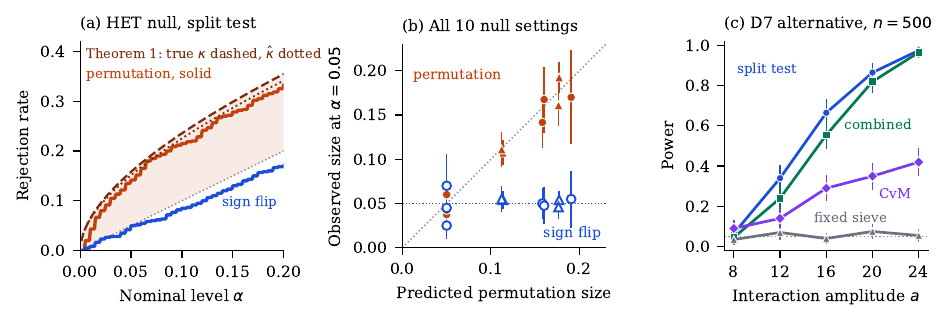}
\caption{(a) Rejection rate against nominal level of the split test under
HET, $n=300$: permutation (solid), the Theorem~\ref{thm:het} prediction with
the true $\kappa$ (dashed) and with $\hat\kappa$ (dotted), and sign flips;
the shaded gap is the size error of permutation. (b) Observed against
predicted permutation size at $\alpha=0.05$ for the split test (circles) and
the fixed sieve (triangles) in the null settings of Table~\ref{tab:null};
filled, permutation; open, sign flips. (c) Power under D7, $n=500$, of the
sign-flip split test (circles), the sign-flip fixed sieve (triangles), their
Bonferroni combination (squares) and the wild-bootstrap Cram\'er--von Mises
test (diamonds). Bars are $\pm2$ Monte Carlo standard errors; dotted lines
mark the diagonal or $0.05$.}
\label{fig:main}
\end{figure}

Under D7 (Table~\ref{tab:power}, Fig.~\ref{fig:main}(c)) the sign-flip
sieve stays near the level, as its blind region predicts, the split test
rises to 0.975 at $a=24$ and the Cram\'er--von Mises test to
0.420; under D3 and MF, inside the sieve span, the ordering of
the split test and the sieve reverses, and the combination keeps between
0.69 and 0.99 of the better power. Differences smaller than about $0.1$ are within
Monte Carlo error at $R=200$. At a fixed amplitude we evaluate Proposition~\ref{prop:power}
heuristically, with $\kappa$ replaced by $v/\hat s^2$. Under D7 with $a=16$ this gives 0.691 for sign
flips and 0.647 for permutation, against 0.645 and
0.680 observed; under D7H it gives 0.165 and
0.311, against 0.190 and 0.345, within
0.05; under D7H permutation exceeds sign flips by 0.155,
against a predicted 0.146.

In Table~S5 the homoscedastic Gaussian calibration of \citet{Jankova2020}
rejects at up to 0.108 under the null, as Theorem~\ref{thm:het}
predicts; in Table~S4 no learner is uniformly best.

\subsection{Diabetes progression data}

The diabetes data of \citet{Efron2004} have $n=442$ patients, ten baseline
covariates and disease progression one year later; the working model is
linear. Its residuals are
heteroscedastic, with Breusch--Pagan p-value 0.004 \citep{BreuschPagan1979}.
Over 20 random splits the sign-flip split test had median p-value
0.223, and the merged $p_{\mathrm X}$ was 0.304 for sign flips and
0.261 for permutation. They agree because $\hat\kappa$ had median 1.06 (range
0.87--1.43, $\max_iu_i^2\le0.13$): heteroscedasticity
distorts permutation only through $\kappa$. The additive
cubic sieve ($M=18$) rejects, with leverage-adjusted sign-flip
p-value 0.003 and feasible permutation size 0.070, as does
the Cram\'er--von Mises test, p-value 0.005; the curvature lies in serum
glucose, triglycerides and age (Supplementary Material). Directions learned from 221 patients missed this smooth additive
effect, while $p_{\mathrm C}$ rejects in every split, which is why we
recommend the combination.

\section{Discussion}\label{sec:disc}

Permutation calibration is not robust to heteroscedasticity, but its
failure is predictable and estimable. For practice we recommend the sign-flip split test, reported with
$\max_iu_i^2$ and, if a permutation p-value is also reported, with the
plug-in size and $s_\kappa$; it can be combined by the Bonferroni rule with a
leverage-adjusted sign-flip fixed sieve on full-sample residuals. Merging splits by $p_{\mathrm X}$
costs little power, 0.605 against 0.665 under D7 with $a=16$.
The split test does not improve on the rate of integrated conditional moment
tests; its advantage is power against deviations a chosen sieve cannot see. Open problems are growing $M$ and a
learner-level guarantee for $\max_iu_i^2\to0$ under $H_0$.

\section*{Declaration of the use of generative AI and AI-assisted technologies}
During the preparation of this work the authors used Claude (Anthropic) in
order to condense an earlier manuscript, implement and run simulation code
and draft parts of the text. After using this tool, the authors reviewed and
edited the content as needed and take full responsibility for the content
of the publication.

\section*{Supplementary material}
The Supplementary Material, which follows the main text, includes the proofs, simulation details,
additional results and a pointer to the code that reproduces every number in the paper.

\clearpage
\setcounter{section}{0}\setcounter{table}{0}\setcounter{equation}{0}
\setcounter{proposition}{0}\setcounter{lemma}{0}\setcounter{remark}{0}
\renewcommand{\theproposition}{S\arabic{proposition}}
\renewcommand{\thelemma}{S\arabic{lemma}}
\renewcommand{\theremark}{S\arabic{remark}}
\renewcommand{\thesection}{S\arabic{section}}
\renewcommand{\thetable}{S\arabic{table}}
\renewcommand{\theequation}{S\arabic{equation}}
\begin{center}\textbf{\large Supplementary material}\end{center}
\section{Notation and standing facts}

Equation, theorem and algorithm numbers without the prefix S refer to the
main paper.

\begin{center}\small
\begin{tabular}{ll}
Symbol & Meaning \\[2pt]
$\cI_1,\cI_2$; $m,k$ & training and held-out index sets; their sizes \\
$w_i=w(X_i)$; $W,W_2$ & working features; full and held-out design \\
$\hat\beta$, $\delta=\beta-\hat\beta$ & least squares on $\cI_1$; its error \\
$\varepsilon_i$, $\sigma_i^2$, $\bar\sigma^2$ & error, $\sigma^2(X_i)$, $\E\{\sigma^2(X)\}$ \\
$e_i$, $e_2$, $\bar e$ & residual $Y_i-w_i\T\hat\beta$, held-out residuals, their mean \\
$u$ & unit direction, $u\T W_2=0$, $\sum_iu_i=0$ \\
$v$, $\hat v$ & $\sum_{i\in\cI_2}u_i^2\sigma_i^2$, $\sum_{i\in\cI_2}u_i^2e_i^2$ \\
$\hat s^2$, $s_e^2$ & $k^{-1}\sum_{i\in\cI_2}(e_i-\bar e)^2$, $(k-1)^{-1}\sum_{i\in\cI_2}(e_i-\bar e)^2$ \\
$\kappa$, $\hat\kappa$, $s_\kappa$ & $v/\bar\sigma^2$, $\hat v/\hat s^2$, $(\sum_iu_i^4e_i^4)^{1/2}/\hat s^2$ \\
$\mathcal G$ & $\sigma$-field of the training half and $(X_i)_{i\in\cI_2}$ \\
$\mathcal D$ & $\sigma$-field of all data \\
$\xi$, $\pi$ & Rademacher sign vector, uniform permutation \\
$\Phi$, $\phi_i$, $\Lambda_n$, $M$ & sieve design, its rows, weight matrix, dimension \\
$\Sigma_\phi$, $\Sigma_\sigma$, $\hat\Sigma$ & limits of $n^{-1}\Phi\T\Phi$, $n^{-1}\sum_i\sigma_i^2\phi_i\phi_i\T$; $n^{-1}\sum_ie_i^2\phi_i\phi_i\T$ \\
$h_n$, $g$, $\mu_n$, $\rho_n$ & local alternative $h_ng$; $h_nu\T g_2/v^{1/2}$; $|u\T g_2|/\|g_2\|$
\end{tabular}
\end{center}

Since $\hat\beta$, $\hat g$ and $u$ are functions of the training half,
$(X_i)_{i\in\cI_2}$ and randomization independent of the held-out outcomes,
they are $\mathcal G$-measurable, and $\|u\|=1$, $u\T W_2=0$, $\sum_iu_i=0$.
Given $\mathcal G$ the errors $\varepsilon_i$ $(i\in\cI_2)$ are independent
with $\E(\varepsilon_i\mid\mathcal G)=0$, $\E(\varepsilon_i^2\mid\mathcal
G)=\sigma_i^2$ and $\E(\varepsilon_i^4\mid\mathcal G)\le C$. Least squares on
$\cI_1$ gives $\|\delta\|=O_p(n^{-1/2})$; $\E\|w(X)\|^4<\infty$ gives
$k^{-1}\sum_{i\in\cI_2}\|w_i\|^4=O_p(1)$ and $\max_{i\in\cI_2}\|w_i\|^2=o_p(k^{1/2})$,
so $\max_i(w_i\T\delta)^2=o_p(1)$ and $\|W_2\delta\|^2=O_p(1)$. Finally
$v\in[c,C^{1/2}]$, because $\sum_iu_i^2=1$ and
$\sigma_i^2\le\{\E(\varepsilon_i^4\mid X_i)\}^{1/2}$. Write
$\eta=\max_{i\in\cI_2}u_i^2$, which tends to zero in probability by
assumption.

\section{The identity (1), oracle exactness and estimated coefficients}

Under $H_0$, $e_i=\varepsilon_i+w_i\T\delta$, so $e_2=\varepsilon_2+W_2\delta$
and (1) follows from $u\T W_2=0$.

\textit{Oracle exactness.} If $\delta=0$ and $\varepsilon_2$ is exchangeable
given $\mathcal G$, the vector $\{(u\T\varepsilon_2)^2,(u\T\pi_1\varepsilon_2)^2,
\dots,\allowbreak(u\T\pi_B\varepsilon_2)^2\}$ is exchangeable given $\mathcal G$; if the
coordinates of $\varepsilon_2$ are independent and symmetric about zero given
$\mathcal G$, $\varepsilon_2$ and $\xi\circ\varepsilon_2$ have the same
conditional law for every fixed $\xi$. In both cases
$\pr(p\le\alpha\mid\mathcal G)\le\lfloor\alpha(B+1)\rfloor/(B+1)$
\citep[Ch.~15]{LehmannRomano2005}.

\textit{Estimated coefficients.} Put $a=W_2\delta$, which is
$\mathcal G$-measurable with $u\T a=0$. Then
$\E(\hat v\mid\mathcal G)=\sum_iu_i^2(\sigma_i^2+a_i^2)$, because the cross
term $2\sum_iu_i^2\varepsilon_ia_i$ has conditional mean zero. The excess
$\sum_iu_i^2a_i^2$ is nonnegative and at most $\eta\|a\|^2=O_p(\eta)$. As the
sign-flip reference law has conditional variance $\hat v$ and the observed
statistic has conditional variance $v$, estimated coefficients widen the
reference law by a relative amount of order $\eta$, which makes sign flips
conservative to first order. Rescaling the held-out residuals by
$(1+\tilde h_i)^{-1/2}$, with $\tilde h_i=w_i\T(W_1\T W_1)^{-1}w_i$, removes
this excess in expectation under homoscedasticity, since then
$\E(e_i^2\mid\mathcal X)=\sigma^2(1+\tilde h_i)$; under heteroscedasticity it
is only approximate, and Table~\ref{tab:ex} shows that it over-corrects when
$m$ is very small.

\section{Proof of Theorem 1}

\textit{Step 1: the observed statistic.} Let $L=u\T e_2=u\T\varepsilon_2$.
Given $\mathcal G$, $L$ is a sum of independent mean-zero terms with variance
$v\ge c$, and its Lyapunov ratio is
$\sum_i\E(u_i^4\varepsilon_i^4\mid\mathcal G)/v^2\le C\eta/c^2\to0$. Hence
$\sup_t|\pr(L\le tv^{1/2}\mid\mathcal G)-\Phi(t)|\to0$ in probability. By the
Berry--Esseen theorem the left-hand side is at most
$0.56\sum_i|u_i|^3\E(|\varepsilon_i|^3\mid\mathcal G)/v^{3/2}\le
0.56\,C^{3/4}c^{-3/2}\eta^{1/2}$, since $\sum_i|u_i|^3\le\max_i|u_i|$.

\textit{Step 2: the studentizer.} Expand
$e_i^2=\varepsilon_i^2+2\varepsilon_ia_i+a_i^2$. First,
$\E[\{\sum_iu_i^2(\varepsilon_i^2-\sigma_i^2)\}^2\mid\mathcal G]\le
C\sum_iu_i^4\le C\eta\to0$. Second, $\sum_iu_i^2a_i^2\le\eta\|a\|^2\to0$, and
the cross term is $o_p(1)$ by the Cauchy--Schwarz inequality. Thus
$\hat v-v\to0$ and $\hat v/v\to1$ in probability, so $T/\hat v\to\chi^2_1$ in
distribution and $\pr(p_{\mathrm S}\le\alpha)\to\alpha$.

\textit{Step 3: sign flips.} Given $\mathcal D$, the variables
$Z_b=\sum_{i\in\cI_2}\xi_{bi}u_ie_i$ are independent and identically
distributed with mean zero and variance $\hat v$, and their Lyapunov ratio is
at most $\max_iu_i^2e_i^2/\hat v$. Now
$\max_iu_i^2e_i^2\le2\max_iu_i^2\varepsilon_i^2+2\eta\max_ia_i^2$, the second
term is $o_p(1)$, and for $t>0$
\[
\pr\Bigl(\max_iu_i^2\varepsilon_i^2>t\Bigm|\mathcal G\Bigr)
\le\sum_i\frac{u_i^4\E(\varepsilon_i^4\mid\mathcal G)}{t^2}\le\frac{C\eta}{t^2}\to0 .
\]
Hence the conditional law of $Z_b/\hat v^{1/2}$ given $\mathcal D$ converges
to $N(0,1)$ in probability. For bounded continuous $f_0,\dots,f_B$,
\[
\E\Bigl\{f_0(L/\hat v^{1/2})\prod_{b=1}^Bf_b(Z_b/\hat v^{1/2})\Bigr\}
=\E\Bigl[f_0(L/\hat v^{1/2})\prod_{b=1}^B
\E\{f_b(Z_b/\hat v^{1/2})\mid\mathcal D\}\Bigr]
\to\prod_{b=0}^B\E f_b(N),
\]
with $N\sim N(0,1)$, so $(T,T_1,\dots,T_B)/\hat v$ converges to $B+1$
independent $\chi^2_1$ variables. The limit is continuous and exchangeable, so
the rank of the first coordinate is uniform on $\{1,\dots,B+1\}$ and
$\pr(p_{\mathrm F}\le\alpha)\to\lfloor\alpha(B+1)\rfloor/(B+1)$.

\textit{Step 4: permutations.} Given $\mathcal D$, let
$Z^\pi=u\T\pi e_2=\sum_ia_i^*b_{\pi(i)}$, with $a_i^*=u_i$ and
$b_i=e_i-\bar e$; since $\sum_iu_i=0$, $\E(Z^\pi\mid\mathcal D)=0$ and
$\mathrm{var}(Z^\pi\mid\mathcal D)=s_e^2$. The combinatorial central limit
theorem of \citet{Hajek1961}, stated for deterministic arrays, gives
$\sup_t|\pr(Z^\pi\le ts_e\mid\mathcal D)-\Phi(t)|\to0$ along any sequence of
arrays satisfying the Lindeberg-type condition that, for every $\tau>0$,
\[
L_k(\tau)=\frac{\sum_{i,j}a_i^{*2}b_j^2\,1\{|a_i^*b_j|>\tau D\}}{\sum_ia_i^{*2}\sum_jb_j^2}\to0,
\qquad D^2=\frac{\sum_ia_i^{*2}\sum_jb_j^2}{k}=\frac{\sum_jb_j^2}{k}.
\]
Since $|a_i^*|\le\eta^{1/2}$, $1\{|a_i^*b_j|>\tau D\}\le1\{b_j^2>\tau^2D^2/\eta\}\le
\eta b_j^2/(\tau^2D^2)$, so
\[
L_k(\tau)\le\frac{\eta}{\tau^2D^2}\,\frac{\sum_jb_j^4}{\sum_jb_j^2}
=\frac{\eta}{\tau^2}\,\frac{k^{-1}\sum_jb_j^4}{D^4}\to0,
\]
because $D^2=\hat s^2\to\bar\sigma^2>0$ and
$k^{-1}\sum_jb_j^4\le27k^{-1}\sum_j(\varepsilon_j^4+a_j^4+\bar e^4)=O_p(1)$.
Here the arrays are random and the condition holds in probability. Every
subsequence has a further subsequence along which $L_k(\tau)\to0$ for all
rational $\tau$ almost surely; along it Hájek's theorem applies
pointwise in the sample, so the supremum above tends to zero almost surely,
and hence in probability along the full sequence. Only $\eta\to0$ and the
fourth-moment bound are used; in particular no rate
for $\eta$ is needed, whereas Hoeffding's (1951) product condition would
require $k^{1/2}\eta\to0$. Let $F_{\mathcal D}$ be the
conditional distribution function of $(Z^\pi)^2/s_e^2$. As $B\to\infty$,
$p_{\mathrm P}=1-F_{\mathcal D}(T/s_e^2)+o_p(1)$ and $F_{\mathcal D}$
converges uniformly to the $\chi^2_1$ distribution function, so
\[
\pr(p_{\mathrm P}\le\alpha)=\pr(T/s_e^2\ge z_{1-\alpha/2}^2)+o(1)
=\pr\bigl(|L|v^{-1/2}\ge z_{1-\alpha/2}\,\kappa^{-1/2}\{1+o_p(1)\}\bigr)+o(1),
\]
because $v/s_e^2=\kappa\{1+o_p(1)\}$ with $\kappa$ bounded away from zero and
infinity. Conditioning on $\mathcal G$ and using the uniform approximation of
Step~1 gives $\E\{2\bar\Phi(z_{1-\alpha/2}\kappa^{-1/2})\}+o(1)$. If
$\kappa\to\kappa_0$ in probability, dominated convergence gives the limit
$2\bar\Phi(z_{1-\alpha/2}\kappa_0^{-1/2})$.

\begin{remark}[A sufficient condition on the learner]
Write $r=(I-P_2)\hat g_2$ and $h_{ii}$ for the diagonal of $P_2$. Since
$|(P_2\hat g_2)_i|\le h_{ii}^{1/2}\|\hat g_2\|$ and $\|\hat g_2\|^2\le
k\max_i\hat g_i^2$,
\[
\eta=\frac{\max_ir_i^2}{\|r\|^2}\le2\,\frac{\max_i\hat g_i^2}{\|r\|^2}\bigl(1+k\max_ih_{ii}\bigr).
\]
If $w$ is bounded, $k\max_ih_{ii}=O_p(1)$, so $\eta\to0$ whenever the
peak-to-average ratio $\max_i\hat g_i^2/(k^{-1}\|r\|^2)$ is $o_p(k)$. This
holds when $\sup_x|\hat g(x)|\le G$ and $k^{-1}\|r\|^2\ge c_g>0$ with
probability tending to one, since then $\eta\le2G^2(1+k\max_ih_{ii})/(kc_g)$.
Bounding $\hat g$, for instance by winsorizing at quantiles fixed on the
training half, secures only the first part. Under $H_0$ a learner fitted to
noise may return an output that is nearly constant or nearly in the span of
$W_2$, so that $k^{-1}\|r\|^2$ is small and $\eta$ is not; the second part is
therefore a genuine assumption, which is why we report $\eta$, and the
projected variance, with the p-value (Table~\ref{tab:diag}).
\end{remark}

\begin{remark}
The decomposition of $\kappa$ in \S~3 follows from $\sum_iu_i^2=1$ and
$\sum_i(u_i^2-k^{-1})=0$; its first term is $1+O_p(k^{-1/2})$ by the central
limit theorem for $\sigma^2(X_i)$, which has finite variance. If the working
model were fitted on all data, $u$ would depend on the held-out outcomes and
Step~1 would need a separate stability argument.
\end{remark}

\section{Proof of Corollary 1 and the standard error of $\hat\kappa$}

By Step~2, $\hat v-v\to0$ in probability, and by Step~4, $\hat
s^2\to\bar\sigma^2>0$, so $\hat\kappa-\kappa\to0$; the map
$t\mapsto2\bar\Phi(z_{1-\alpha/2}t^{-1/2})$ is bounded and continuous on
$(0,\infty)$ and $\kappa$ is bounded away from zero and infinity, so
dominated convergence and Theorem~1(ii) give the second statement.
Moreover
$\hat\kappa-\kappa=\{\sum_iu_i^2(\varepsilon_i^2-\sigma_i^2)\}/\bar\sigma^2
+O_p(\eta^{1/2}\|a\|)+O_p(k^{-1/2})$, and the leading term has conditional
variance $\sum_iu_i^4\mathrm{var}(\varepsilon_i^2\mid X_i)/\bar\sigma^4\le
\sum_iu_i^4\E(\varepsilon_i^4\mid X_i)/\bar\sigma^4$, whose plug-in is
$s_\kappa^2$. The plug-in replaces $\E(\varepsilon_i^4\mid X_i)$ by $e_i^4$
and ignores the terms in $a$ and in $\hat s^2$, so $s_\kappa$ is only an
approximate standard error, and the leading term is skewed; we therefore do
not claim that $\hat\kappa\pm2s_\kappa$ is conservative. Table~\ref{tab:diag}
reports its coverage and that of the cruder Chebyshev interval
$\hat\kappa\pm\alpha_0^{-1/2}s_\kappa$ with $\alpha_0=0.05$. Because
$t\mapsto2\bar\Phi(z_{1-\alpha/2}t^{-1/2})$ is increasing, either interval
maps to an interval for the size of the permutation test.

\section{Proof of Theorem 2}

Write $S(v)=n^{-1/2}\Phi\T v$ and let $\mathcal X$ be generated by
$X_1,\dots,X_n$. Because $\Phi\T W=0$ and $e=(I-P_W)\varepsilon$,
$S(e)=S(\varepsilon)$ and $Q(e)=S(\varepsilon)\T\Lambda_nS(\varepsilon)$.
Put $\eta_\phi=n^{-1}\max_i\|\phi_i\|^2\to0$.

\textit{Step 1: the observed statistic.} Given $\mathcal X$, for fixed
$t\in\mathbb R^M$, $t\T S(\varepsilon)$ is a sum of independent mean-zero terms
with variance $t\T\Sigma_{\sigma,n}t\ge c\,t\T\Sigma_{\phi,n}t$, where
$\Sigma_{\phi,n}=n^{-1}\Phi\T\Phi$, and its Lyapunov ratio is at most
$C\max_i(t\T\phi_i)^2/(n\,c^2\,t\T\Sigma_{\phi,n}t)\le C\|t\|^2\eta_\phi/(c^2\,t\T\Sigma_{\phi,n}t)\to0$.
By the Cram\'er--Wold device $S(\varepsilon)\to N(0,\Sigma_\sigma)$
conditionally, and $Q(e)\to\sum_j\mu_jZ_j^2$.

\textit{Step 2: sign flips.} Given $\mathcal D$, $S(\xi\circ e)$ has mean zero
and covariance $\hat\Sigma$. The fluctuation
$n^{-1}\sum_i(\varepsilon_i^2-\sigma_i^2)\phi_i\phi_i\T$ has conditional second
moment at most $Cn^{-2}\sum_i\|\phi_i\|^4\le C\eta_\phi\,\mathrm{tr}(n^{-1}\Phi\T\Phi)\to0$,
and the terms in $\delta$ are $o_p(1)$, so $\hat\Sigma-\Sigma_{\sigma,n}\to0$.
The conditional Lyapunov condition for $t\T S(\xi\circ e)$ holds by the
argument of Step~3 of the proof of Theorem~1 with $u_i$ replaced by
$t\T\phi_i/(n\,t\T\Sigma_{\phi,n}t)^{1/2}$, whose squared maximum is
$O_p(\eta_\phi)$. The rank argument of Step~3 then gives part (i).
Leverage-adjusted flips of $e_i(1-h_{ii})^{-1/2}$, with $h_{ii}$ the diagonal
of $P_W$, satisfy the same argument because $\max_ih_{ii}\to0$.

\textit{Step 3: permutations.} As $\sum_i\phi_i=0$,
$\E\{S(\pi e)\mid\mathcal D\}=0$ and
$\mathrm{cov}\{S(\pi e)\mid\mathcal D\}=s_e^2\,n^{-1}\Phi\T\Phi$. For fixed
$t$, $t\T S(\pi e)=n^{-1/2}\sum_i(t\T\phi_i)e_{\pi(i)}$ is a linear
permutation statistic, and the bound of Step~4 of the proof of Theorem~1, with
$\eta$ replaced by $\max_i(t\T\phi_i)^2/\sum_i(t\T\phi_i)^2=O_p(\eta_\phi)$,
verifies H\'ajek's condition. Hence $S(\pi e)\to N(0,\bar\sigma^2\Sigma_\phi)$
conditionally, the permuted statistics converge to $\sum_j\nu_jZ_j^2$, and
part (ii) follows as in Step~4; the law of $\sum_j\nu_jZ_j^2$ is continuous,
so $c_\alpha$ is well defined.

\textit{Step 4: the feasible spectra.} By Step~2, $\hat\Sigma\to\Sigma_\sigma$,
and $\hat s^2\to\bar\sigma^2$, $n^{-1}\Phi\T\Phi\to\Sigma_\phi$ and
$\Lambda_n\to\Lambda$, so $\hat\mu\to\mu$ and $\hat\nu\to\nu$ in probability.
The map $(\mu,\nu)\mapsto\pi_\alpha(\mu,\nu)$ is continuous at every point
with $\nu\neq0$, because $c_\alpha$ is then a continuous function of $\nu$ and
$\sum_j\mu_jZ_j^2$ has a continuous law, which proves part (iii).

When $M=1$ and $\Lambda=1$, $\mu_1/\nu_1=\kappa$ in the limit, and the two
spectra coincide when $\E[\{\sigma^2(X)-\bar\sigma^2\}\phi(X)\phi(X)\T]=0$.
For the ridge statistic of the simulations,
$Q_{\mathrm{ridge}}(v)=n^{-1}v\T\Phi A^{-1}\Phi\T\Phi A^{-1}\Phi\T v$ with
$A=\Phi\T\Phi+\lambda I$, so $\Lambda_n=A^{-1}\Phi\T\Phi A^{-1}$ and
$n\Lambda_n\to\Sigma_\phi^{-1}$; the three calibrations are invariant to the
factor $n$.

\section{Proof of Proposition 1}

Under the local alternative,
$e_i=\varepsilon_i+h_ng(X_i)+w_i\T(\beta-\hat\beta)$, with $\beta$ the
population projection coefficient, and $u\T W_2=0$ gives
$u\T e_2=u\T\varepsilon_2+h_nu\T g_2$, so $T/v=(L/v^{1/2}+\mu_n)^2$ with
$\mu_n$ $\mathcal G$-measurable. By Step~1,
$\sup_c|\pr\{(L/v^{1/2}+\mu_n)^2\ge c\mid\mathcal G\}-\Psi(\mu_n^2,c)|\to0$
in probability, uniformly in $c$, since the normal approximation is uniform
over half-lines. Because $g$ is bounded and $h_n\to0$, the terms $h_ng(X_i)$
add at most $h_n^2\|g\|_\infty^2+2h_n\|g\|_\infty\hat v^{1/2}$ to $\hat v$ and
$O_p(h_n)$ to $\hat s^2$, and they leave the Lindeberg bounds of Steps~3
and~4 unchanged. Hence the sign-flip and permutation reference laws converge
to $N(0,v)$ and $N(0,\bar\sigma^2)$ exactly as under $H_0$, and as
$B\to\infty$, $p_{\mathrm F}$ and $p_{\mathrm S}$ reject when
$T/v\ge\chi^2_{1,1-\alpha}$ and $p_{\mathrm P}$ when
$T/v\ge\chi^2_{1,1-\alpha}/\kappa$, up to $o_p(1)$. Taking expectations over
$\mathcal G$ proves the proposition. Consistency for fixed alternatives
($h_n=h$) follows in the same way, since $\hat v$ and $s_e^2$ stay bounded
while $T$ grows like $k\rho_n^2$.

For the fixed sieve the analogous correlation is zero whenever $g$ is
orthogonal to the sieve span. Under independent uniform covariates,
$(x_1-1/2)(x_2-1/2)(x_3-1/2)$ is orthogonal to every function of at most two
coordinates, so the additive-plus-bilinear sieve has no population signal
against it at any amplitude.

\section{The fixed spline sieve and the Cram\'er--von Mises test}

For each coordinate the sieve uses $x_j,x_j^2,x_j^3$ and
$(x_j-\tau_{jl})_+^3$ with $K$ interior knots $\tau_{jl}$ at empirical
quantiles, plus $(x_j-1/2)(x_l-1/2)$ for all $j<l$; columns are standardized
and residualized against $W$. The statistic is
$n^{-1}\|\Phi(\Phi\T\Phi+0.5I)^{-1}\Phi\T e\|^2$ at full-sample least-squares
residuals. The permutation calibration permutes $e$; the sign-flip
calibration uses $\xi_i e_i(1-h_{ii})^{-1/2}$, the leverage adjustment of
\citet{DavidsonFlachaire2008}. It is unbiased only under homoscedasticity,
where $\E(e_i^2\mid\mathcal X)=\sigma^2(1-h_{ii})$, and it matters for $M=45$ at $n=300$ because a
relative variance error of order $q/n$ moves the upper quantile of a
weighted sum of 45 $\chi^2_1$ variables noticeably (Table~\ref{tab:sievecal}).
Cross-fitted residuals should not be used: for them
$\Phi\T e^{\mathrm{cf}}-\Phi\T\varepsilon$ does not vanish, no theorem covers the
statistic, and with five folds its sign-flip null rejection rates under D1
and HET, $n=300$, were 0.065 and 0.077.

The Cram\'er--von Mises test of \citet{Stute1998} uses
$R_n(x)=n^{-1/2}\sum_ie_i1(X_i\le x)$, with the componentwise order, and
$W_n=n^{-1}\sum_jR_n(X_j)^2$; its wild bootstrap multiplies the residuals by
Rademacher signs, refits the working model and recomputes $W_n$, with
$B=199$.

\begin{table}
\centering
\tbl{Null rejection rates at $\alpha=0.05$ of the fixed sieve on full-sample residuals: permutation, plain sign flips and leverage-adjusted sign flips}{
\begin{tabular}{lccccccc}
Design & $n$ & $R$ & $M$ & Permutation & Sign flip & Adjusted flip \\[2pt]
D1 & 300 & 1000 & 20 & 0.052 & 0.056 & 0.043 \\
D1 & 300 & 1000 & 45 & 0.067 & 0.065 & 0.052 \\
HET & 300 & 1000 & 20 & 0.107 & 0.066 & 0.059 \\
HET & 300 & 1000 & 45 & 0.190 & 0.074 & 0.067 \\
MF, $a=0$ & 500 & 400 & 20 & 0.055 & 0.065 & 0.050 \\
MF, $a=0$ & 500 & 400 & 45 & 0.062 & 0.070 & 0.052 \\
HET$^*$ & 300 & 2000 & 20 & 0.107 & 0.063 & 0.054 \\
HET$^*$ & 300 & 2000 & 45 & 0.193 & 0.068 & 0.054 \\
HET$^*$ & 1000 & 1000 & 20 & 0.111 & 0.055 & 0.055 \\
HET$^*$ & 1000 & 1000 & 45 & 0.161 & 0.049 & 0.046 \\
\end{tabular}}
\label{tab:sievecal}
\begin{tabnote}
Adjusted flip, signs flipped on $e_i(1-h_{ii})^{-1/2}$; HET$^*$, the independent replicates of Table~1 of the main paper.
\end{tabnote}
\end{table}

\section{Simulation details and additional results}

Each replicate draws its data from
\texttt{SeedSequence((20261029, design index, replicate))}; the revision
simulations reuse these data with resampling streams from
\texttt{SeedSequence((20261029, 404, design index, replicate))} (split
test), $505$ (Cram\'er--von Mises), $707$ (sieve) and $808$ (oracle
calibrations); HET2 has design index 20. The network ensemble is
the reference implementation \texttt{kan\_ensemble\_direction}: eight
members, width $d+1=6$, grid size 2, cubic splines, ridge penalty $10^{-3}$,
learning rate $10^{-2}$, 800 full-batch Adam steps, fixed initialization seed
0. Split~0 is the first-half/second-half partition; in multi-split
replicates, splits 1--4 are independent uniformly random partitions. The
fixed-sieve checks of Theorem~2 use \texttt{SeedSequence((20261031, design
index, replicate))}; the true-spectrum prediction is averaged over the first
300 replicates with $20\,000$ Monte Carlo draws of each weighted sum, and the
feasible prediction of Theorem~2(iii) uses the same draws with $\hat\Sigma$
and $\hat s^2$.

\textit{Multi-split merging.} Over the first 200 null replicates of
D1, rejection rates of the single-split, twice-the-mean and exchangeable
sign-flip p-values are 0.030, 0.000 and 0.030;
over 200 replicates of D7 with $a=16$ they are 0.665,
0.335 and 0.605.

\textit{Small samples, skewness and leverage.} Table~\ref{tab:ex} uses a
deterministic ridge learner on the pairwise products of the covariates,
fitted to the training residuals with penalty one, $m=\lfloor n/2\rfloor$,
$d=5$ and errors $\exp\{2(X_1-1/2)\}\eta$ with $\eta$ standard normal or a
centred standard exponential variable. Sign flips built from the true
errors are exact. With estimated coefficients all calibrations are
conservative at $n=40$ and approach the level as $n$ grows. The
prediction-leverage adjustment of \S~S2 removes the conservativeness from
$n=80$ on but over-corrects at $n=40$, so we keep the unadjusted version,
which errs on the safe side. With skewed errors studentized permutation and
sign flips behave alike at these sample sizes, and the studentized
$\chi^2_1$ p-value is the most conservative.

\begin{table}
\centering
\tbl{Rejection rates at $\alpha=0.05$ of the split test with a fixed learner under heteroscedastic errors and small samples}{
\begin{tabular}{llcccccc}
 & & \multicolumn{3}{c}{Sign flip} & & & \\
Errors & $n$ & Oracle & Estimated & Adjusted & Permutation & Stud perm & Stud $\chi^2_1$ \\[2pt]
normal & 40 & 0.051 & 0.025 & 0.072 & 0.030 & 0.027 & 0.014 \\
normal & 80 & 0.049 & 0.031 & 0.055 & 0.042 & 0.033 & 0.021 \\
normal & 160 & 0.050 & 0.042 & 0.049 & 0.053 & 0.044 & 0.036 \\
skewed & 40 & 0.045 & 0.024 & 0.078 & 0.034 & 0.026 & 0.013 \\
skewed & 80 & 0.049 & 0.031 & 0.055 & 0.039 & 0.032 & 0.024 \\
skewed & 160 & 0.051 & 0.041 & 0.053 & 0.058 & 0.042 & 0.035 \\
\end{tabular}}
\label{tab:ex}
\begin{tabnote}
Oracle, reference built from the true errors; Estimated, from the held-out residuals; Adjusted, from residuals rescaled by $(1+\tilde h_i)^{-1/2}$; 3000 replicates per row, $B=199$, Monte Carlo standard errors at most 0.005.
\end{tabnote}
\end{table}

\textit{Reliability of the diagnostic.} Table~\ref{tab:diag} reports, over
the revision replicates of HET and D1 ($n=300$), the distribution of
$\eta=\max_iu_i^2$, the relative standard error $s_\kappa/\hat\kappa$, the
coverage of $\hat\kappa\pm2s_\kappa$ for $\kappa$, and how often the rule
``plug-in size $>1.5\alpha$'' agrees with the same rule applied to the true
$\kappa$. It also splits the null rejection rates by whether $\eta$ is below
or above its median, which shows that the under-rejection under D1 comes
from replicates with a dominant direction coordinate.

\begin{table}
\centering
\tbl{Diagnostics and oracle checks for the split test}{
\begin{tabular}{lcccccccc}
Design & $n$ & $R$ & $\eta$ & Peak & $s_\kappa/\hat\kappa$ & Cov.\ $2s_\kappa$ & Cov.\ Cheb. & Flag \\[2pt]
D1 & 300 & 400 & 0.063 & 10.7 & 0.229 & 0.965 & 0.998 & 0.863 \\
D1 & 1000 & 200 & 0.028 & 14.3 & 0.140 & 0.985 & 1.000 & 0.945 \\
HET & 300 & 600 & 0.106 & -- & 0.350 & 0.935 & 0.985 & 0.912 \\
HET & 1000 & 200 & 0.064 & 33.5 & 0.256 & 0.940 & 0.990 & 0.990 \\
HET2 & 300 & 400 & 0.105 & 18.1 & 0.373 & 0.907 & 0.993 & 0.880 \\
\\[-4pt]
 & & & \multicolumn{3}{c}{Oracle, true errors} & \multicolumn{3}{c}{Held-out residuals} \\
Design & $n$ & sd$(z)$ & Exact $\chi^2_1$ & Flip & Perm & Flip & Perm & Stud $\chi^2_1$ \\[2pt]
D1 & 300 & 0.96 & 0.035 & 0.035 & 0.043 & 0.025 & 0.037 & 0.030 \\
D1 & 1000 & 0.98 & 0.065 & 0.075 & 0.060 & 0.070 & 0.060 & 0.065 \\
HET & 300 & -- & -- & -- & -- & 0.050 & 0.142 & 0.043 \\
HET & 1000 & 0.96 & 0.035 & 0.050 & 0.190 & 0.055 & 0.170 & 0.050 \\
HET2 & 300 & 1.01 & 0.048 & 0.060 & 0.170 & 0.048 & 0.168 & 0.043 \\
\end{tabular}}
\label{tab:diag}
\begin{tabnote}
$\eta$, median of $\max_iu_i^2$; Peak, median held-out peak-to-average ratio of $\hat g$; $s_\kappa/\hat\kappa$, median relative standard error; Cov., coverage of $\kappa$ by $\hat\kappa\pm2s_\kappa$ and by the Chebyshev interval $\hat\kappa\pm0.05^{-1/2}s_\kappa$; Flag, agreement of the rule $2\bar\Phi(z_{0.975}\hat\kappa^{-1/2})>0.075$ with the same rule at the true $\kappa$; sd$(z)$, standard deviation of $z=u\T\varepsilon_2/v^{1/2}$, which is exactly standard normal; Exact $\chi^2_1$, the test $z^2\ge\chi^2_{1,0.95}$, valid by construction; lower panel, null rejection rates at $\alpha=0.05$; the HET replicates at $n=300$ predate the oracle columns.
\end{tabnote}
\end{table}

\textit{Comparison with normal approximations.} The errors are
$\exp\{2(X_1-1/2)\}\eta$ with $\eta$ a centred standard exponential or a
scaled $t_5$ variable; D7 has $a=24$; all methods use the same split, the
working model fitted on the training half and $B=499$. The residual-prediction
type test fits a random forest with 200 trees and minimum leaf size 5 to the
training residuals, projects its held-out predictions off the working span and
uses $u\T e_2/(\hat\sigma\|u\|)$ against a one-sided normal reference, which
mirrors the Gaussian calibration of \citet{Jankova2020}. The
projected-covariance type test divides the network direction by a
random-forest estimate of $E(e^2\mid X)$ from the training half, truncated
below at a tenth of the mean squared residual, and uses
$k^{1/2}\bar L/\mathrm{sd}(L)$ with $L_i=e_iu_i$, which mirrors the
single-split version of \citet{Lundborg2024}. These are adaptations, not the
authors' implementations. Seeds are \texttt{SeedSequence((20261030, design
index, replicate))}.

\begin{table}
\centering
\tbl{Rejection rates of the two-sided sign-flip split test at $\alpha=0.05$ with different direction learners}{
\begin{tabular}{lccccc}
Design & $R$ & KAN & MLP & RF & Bonf \\[2pt]
D7, $a=16$, $n=500$ & 200 & 0.675 & 0.885 & 0.125 & 0.815 \\
Single index, $n=200$ & 200 & 0.170 & 0.235 & 0.130 & 0.160 \\
Single index, $n=500$ & 200 & 0.565 & 0.835 & 0.510 & 0.795 \\
MF, $a=0.75$, $n=200$ & 200 & 0.155 & 0.075 & 0.215 & 0.145 \\
MF, $a=0.75$, $n=500$ & 200 & 0.545 & 0.295 & 0.705 & 0.645 \\
\end{tabular}}
\label{tab:lrn}
\begin{tabnote}
KAN, ensemble of Kolmogorov--Arnold networks; MLP, ensemble of one-hidden-layer perceptrons; RF, random forest; Bonf, Bonferroni combination of the three. Monte Carlo standard errors are at most 0.035.
\end{tabnote}
\end{table}

\textit{Learner comparison.} In Table~\ref{tab:lrn} the perceptron
ensemble has eight members with one hidden layer of 16 tanh units and is
trained like the network ensemble; the random forest has 200 trees and
minimum leaf size 5. All learners see the same split, residuals and sign
vectors, with $B=499$. The single-index design has
$Y=X\T\beta+0.5\sin\{\pi(X_1+X_2+X_3)\}+\eta$. Seeds are
\texttt{SeedSequence((20261101, design index, replicate))}.

\begin{table}
\centering
\tbl{Rejection rates at $\alpha=0.05$ with heteroscedastic, non-normal errors}{
\begin{tabular}{lccccccc}
Design & $R$ & Flip & Flip$^{w}$ & Flip$_1$ & Flip$_1^{w}$ & RP & PCM \\[2pt]
Skewed, $n=100$, null & 500 & 0.040 & 0.038 & 0.062 & 0.052 & 0.080 & 0.058 \\
Skewed, $n=200$, null & 500 & 0.044 & 0.032 & 0.044 & 0.034 & 0.106 & 0.034 \\
$t_5$, $n=100$, null & 500 & 0.038 & 0.034 & 0.048 & 0.040 & 0.076 & 0.038 \\
$t_5$, $n=200$, null & 500 & 0.038 & 0.042 & 0.042 & 0.044 & 0.108 & 0.048 \\
Skewed, $n=200$, D7 & 300 & 0.103 & 0.130 & 0.170 & 0.170 & 0.107 & 0.183 \\
$t_5$, $n=200$, D7 & 300 & 0.083 & 0.103 & 0.130 & 0.147 & 0.127 & 0.147 \\
\end{tabular}}
\label{tab:cmp}
\begin{tabnote}
Flip, two-sided sign-flip test of Algorithm~1; Flip$^{w}$, the same with the variance-weighted direction; subscript 1, one-sided versions; RP, residual-prediction type test with a random-forest direction and homoscedastic normal calibration, one-sided; PCM, projected-covariance type test with the variance-weighted direction and studentized normal calibration, one-sided. D7 has $a=24$. Monte Carlo standard errors are at most 0.022.
\end{tabnote}
\end{table}

\textit{Diabetes data.} The data are \texttt{load\_diabetes(scaled=False)}
from scikit-learn; covariates are rescaled to $[0,1]$ by their sample range,
which depends on the covariates only. Each of the 20 splits draws a uniformly
random half from \texttt{SeedSequence((20261118, split))}, and all
calibrations use $B=999$. Per split, $\hat\kappa\pm2s_\kappa$ mapped to the
size scale had upper end at most 0.185. Leverage-adjusted sign-flip
tests of the quadratic and cubic terms of one covariate at a time give
p-values 0.002 for glucose, 0.010 for triglycerides,
0.007 for age and 0.070 for body mass index, and above $0.2$ for
the others; these are unadjusted and only locate the curvature. Full-sample
RESET with $\hat y^2$ gives 0.006 with the classical $F$ calibration
and 0.002 with sign flips; its direction has $\hat\kappa=0.73$,
so a permutation calibration of it would have been conservative.

\textit{Code and data.} All code and data are available at
\url{https://github.com/momarci13/Permutation_test}. The repository consists
of a single Jupyter notebook and the files it reads and writes. The notebook
implements the calibrations and the merging rule, contains the simulation
code for every experiment reported here, and rebuilds every table, number
and figure of the paper and of this supplement from the stored replicate-level results; it can also rerun all simulations from their seeds.

\bibliography{refs}

\end{document}